\documentclass[conference]{IEEEtran}
\usepackage{cite}
\usepackage{amsmath,amssymb,amsfonts}
\usepackage{graphicx}
\usepackage{needspace}
\usepackage[colorlinks=true,allcolors=blue,bookmarks=false]{hyperref}
\makeatletter
\AtBeginDocument{%
  \def\hyper@link#1#2#3{{\color{blue}#3}\Hy@xspace@end}%
  \def\hyper@linkstart#1#2{\begingroup\color{blue}}%
  \def\hyper@linkend{\endgroup\Hy@xspace@end}%
  \def\hyper@linkurl#1#2{{\color{blue}#1}\Hy@xspace@end}%
  \def\hyper@linkfile#1#2#3{{\color{blue}#1}\Hy@xspace@end}%
}
\makeatother
\newtheorem{theorem}{Theorem}

\newcommand{\R}{\mathbb R}

\newcommand{\E}{\mathbb E}
\newcommand{\supp}{\operatorname{supp}}
\newcommand{\KL}{D}
\newcommand{\norm}[1]{\lVert#1\rVert}
\DeclareMathOperator*{\argmax}{arg\,max}
\hypersetup{pdftitle={A Finite-to-Infinite Ring Transition in First Arrival Position Channels},pdfauthor={Yen-Chi Lee}}
\begin{document}
\title{A Finite-to-Infinite Ring Transition in First Arrival Position Channels Under a Mean Radial Displacement Constraint}
\author{\IEEEauthorblockN{Yen-Chi Lee}
\IEEEauthorblockA{\textit{Department of Mathematics}\\
\textit{National Central University}\\
Taoyuan, Taiwan\\
yclee@math.ncu.edu.tw}}
\maketitle
\thispagestyle{empty}

\begin{abstract}
How does the input budget affect the geometry of capacity-achieving signaling in first arrival position (FAP) channels? We answer this question by establishing a \mbox{finite-to-infinite ring} transition in the two-dimensional FAP channel with positive normal drift and symmetric isotropic normal inverse Gaussian noise. Under a mean radial displacement constraint with no peak constraint, the capacity-achieving input changes from a finite mixture of uniform circle distributions below a unique finite critical budget to a countably infinite mixture with unbounded, locally finite radii at and above it. This threshold occurs when the capacity derivative equals the exponential noise-tail rate. Resolving the support geometry at this equality requires going beyond leading-order growth, because the linear input cost and the negative log-noise density grow at the same rate. We show that the logarithmic tail correction rules out bounded optimal support at the critical budget, placing the threshold itself in the infinite-ring regime. Moreover, as the budget approaches the threshold from below, both the ring count and the outermost radius diverge, while capacity remains continuously differentiable across the transition. To complement this geometric characterization with quantitative guarantees, we use interval arithmetic for unit noise parameters to certify a critical budget between 0.065 and 2.02 and establish that fixed-radius on--off signaling achieves over 99 percent of capacity for every positive budget at most 0.001.
\end{abstract}


\setlength{\abovedisplayskip}{5pt plus 1pt minus 1pt}
\setlength{\belowdisplayskip}{5pt plus 1pt minus 1pt}

\begin{figure*}[!t]
\centering
\includegraphics[width=.85\textwidth]{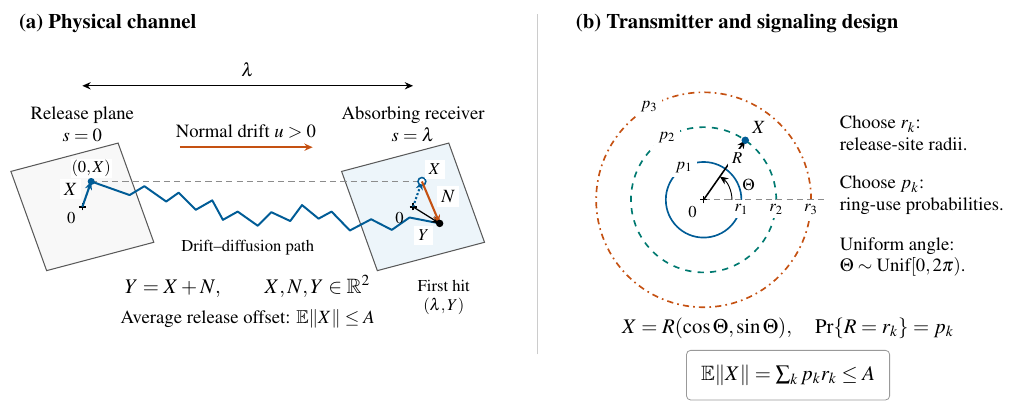}
\caption{Normal-drift FAP channel~\cite{lee2024,lee2026scaling} and spatial signaling. (a) Release at $(0,X)$ gives a first hit at $(\lambda,Y)$, with $N=Y-X$; the open point is the normal projection of $X$. (b) A ring law chooses $r_k$ with probability $p_k$ and an independent uniform angle, giving $\E\norm X=\sum_kp_kr_k\le A$. Rings are illustrative; crosses mark reference origins, not atoms.}
\label{fig:physical-and-design}
\end{figure*}

\section{Introduction}\label{sec:intro}

Capacity-achieving input support determines the amplitudes required for optimal signaling. We study how this support depends on the input budget in the first arrival position (FAP) channel~\cite{lee2024,lee2026scaling}. In this channel, a transmitter selects a particle's transverse release position, and a receiver observes its first hit on an absorbing plane. The resulting first-hit distribution is an exit measure of the diffusion generator~\cite{lee2026pre} and determines the channel's additive noise law. Under isotropic diffusion and positive normal drift toward the plane, this noise law is obtained by mixing Gaussian transverse displacement over the inverse-Gaussian (IG) hitting time. The resulting noise has a symmetric isotropic normal inverse Gaussian (NIG) distribution~\cite[Sec.~III and App.~B]{lee2026scaling}, which belongs to the generalized-hyperbolic family~\cite{bn1982,bn1997}.

Previous studies of the FAP channel give noise laws, capacity bounds~\cite{lee2024}, and high-power scaling~\cite{lee2026scaling} under a \emph{second-moment constraint}. Related work also characterizes how normal drift changes the FAP noise from Cauchy behavior at zero drift to exponential tail decay under positive drift~\cite{lee2026tail}. Building on these results, we keep the noise distribution fixed and instead study how the input budget changes the geometry of the capacity-achieving input. Specifically, we impose $\E\norm X\le A$ in two receiving dimensions, with no peak constraint. This \emph{mean radial displacement constraint} limits the average distance from a reference origin and couples release-site placement with signaling probabilities. Under this constraint, we ask whether finitely many release radii suffice to achieve capacity at every finite budget.

This support question has precedents in channels with peak constraints. For scalar Gaussian channels, the capacity-achieving input has finite support~\cite{smith1971}; for quadrature Gaussian channels, it is a finite mixture of uniform distributions on circles under average and peak-power constraints~\cite{shamai1995}. Beyond these structural results, bounds on the number of support points and shells are available for amplitude-constrained Gaussian channels~\cite{dytso2020}. More recently, attention has turned to how optimal support changes with the constraint level, including local support changes in amplitude-constrained AWGN channels~\cite{barletta2026} and budget-dependent transitions in peak-constrained uniform-noise channels~\cite{stapmanns2026}. In all these settings, a peak constraint confines the input support to a compact region. Our mean radial displacement constraint imposes no such confinement and permits unbounded release radii.

Without this confinement, the relative growth of the input cost and the negative log-noise density becomes central to the support question. For scalar additive channels with monotone noise tails, the Fahs--Abou-Faycal criteria~\cite{fahs2018}, under their regularity assumptions, yield bounded optimal support when the cost grows strictly faster than the negative log-noise density, and unbounded support when it grows strictly slower. To examine this comparison for the positive-drift FAP channel, we use the density asymptotic
\begin{equation}\label{eq:tailintro}
-\log f(re_1)=ur+2\log r+O(1),\qquad r\to\infty,
\end{equation}
where $e_1=(1,0)$. Thus, quadratic cost grows faster than the negative log-noise density, whereas radial linear cost has the \emph{same leading growth}. This equal-growth regime falls outside the conclusions of the strict-growth criteria. We address it by combining analytic support arguments~\cite{tchamkerten2004,dytso2018} with the logarithmic tail correction.

Our main result is a finite-to-infinite ring transition at a unique finite budget $A_c$, characterized by $C'(A_c)=u$. The capacity-achieving input uses finitely many rings for $A<A_c$ and infinitely many rings with unbounded radii for $A\ge A_c$, with locally finite radii at every budget. As $A\uparrow A_c$, both the ring count and the outermost radius diverge, while capacity remains continuously differentiable across this geometric transition. This divergence does not, however, imply monotone growth of the ring count with the budget. Complementing these structural results, numerical certificates bound $A_c$ and establish a uniform small-budget near-capacity guarantee for explicit on--off signaling, without requiring identification of an exact capacity-achieving input.

The remainder of this paper is organized as follows. Section~\ref{sec:model} presents the model and main theorem; Section~\ref{sec:proof} gives its proof. Section~\ref{sec:numerics} reports numerical results, Section~\ref{sec:conclusion} concludes, and Appendix~\ref{app:numerics} summarizes the numerical procedure.

\section{Channel Model and Main Result}\label{sec:model}

To formalize the support question, consider the additive channel $Y=X+N$, where $X,N\in\R^2$ are independent. Under isotropic diffusion and positive normal drift toward the receiving plane, the symmetric isotropic NIG noise has density~\cite{lee2024,lee2026scaling}
\begin{equation}\label{eq:noise}
f(n)=\frac{\lambda(1+u\rho)}{2\pi\rho^3}e^{-u(\rho-\lambda)},
\qquad \rho=\sqrt{\lambda^2+\norm n^2},
\end{equation}
with fixed $\lambda,u>0$. In normalized diffusion units, $\lambda$ is the distance to the receiving plane and $u$ is the normal drift toward it. Particle propagation is three-dimensional, while the observed transverse displacement lies in $\R^2$.

The Gaussian-mixture construction described in the Introduction gives the equivalent representation $N\stackrel{d}{=}\sqrt{T}Z$, where $Z\sim\mathcal N(0,I_2)$ is independent of the IG hitting time $T$. This hitting time has mean $\lambda/u$ and shape $\lambda^2$, and the same $T$ scales both transverse coordinates. In the NIG parameterization~\cite[App.~B]{lee2026scaling}, $\alpha=u$, $\delta=\lambda$, the location and skewness are zero, and the dispersion is the identity.

We fix this noise law and let $X$ specify the lateral release position relative to a reference origin (Fig.~\ref{fig:physical-and-design}). The input is subject only to the mean radial displacement constraint $\E\norm X\le A$, with no peak or second-moment constraint. The corresponding capacity is
\begin{equation}\label{eq:capacity}
C(A)=\sup_{F:\,\int\norm x\,dF(x)\le A} I(X;X+N),
\end{equation}
measured in nats/use, with all distances expressed in fixed spatial units.

To state the main result, we introduce notation for the output law, noise moments, and circular input components. For an input distribution $F$, let $q_F=f*F$ be the output density, and write $h_f=h(N)$ and $M_1=\E\norm N$. Let $\sigma_r$ denote the uniform distribution on the radius-$r$ circle, with $\sigma_0=\delta_0$. Finally, define the divergence associated with a displacement of length $r$ and its largest value per unit displacement by
\begin{equation}\label{eq:kappa}
d(r)=\KL(f(\cdot-re_1)\|f),\qquad
\kappa=\sup_{r>0}\frac{d(r)}r.
\end{equation}
Here $d(r)$ compares the output law for a release at $re_1$ with the zero-cost release at the origin. Dividing by $r$ measures this distinguishability per unit of displacement cost.

The following theorem first establishes uniqueness and rotational symmetry of the optimal input, together with regularity of the capacity function. It then characterizes the transition from finitely many to infinitely many optimal radii by comparing the marginal capacity $C'(A)$ with the noise-tail slope $u$.

\Needspace{3\baselineskip}
\begin{theorem}\label{thm:main}
For every $\lambda,u>0$ and $A>0$, the optimal input $F_A$ is unique, rotationally invariant, and satisfies $\E\norm X=A$. Capacity is strictly increasing, strictly concave, and continuously differentiable on $(0,\infty)$. Its derivative $\nu(A)=C'(A)>0$ is continuous and strictly decreasing. The following hold.
\begin{enumerate}
\item \emph{Support transition.} There is a unique $A_c\in(0,\infty)$ with $\nu(A_c)=u$, and
\begin{equation}\label{eq:criterion}
\supp F_A\text{ is bounded}\quad\Longleftrightarrow\quad \nu(A)>u.
\end{equation}
Consequently, $F_A$ uses finitely many circles for $A<A_c$ and countably infinitely many circles with unbounded radii for $A\ge A_c$.
\item \emph{Radial geometry.} The radial support of $F_A$ is locally finite. Each bounded interval contains only finitely many support radii. Thus
\begin{equation}\label{eq:rings}
\begin{gathered}
F_A=\sum_k p_k\sigma_{r_k},\qquad p_k>0,\qquad \sum_kp_k=1,\\
\sum_kp_kr_k=A.
\end{gathered}
\end{equation}
A radius $r_k=0$ represents an atom at the origin.
\item \emph{Behavior at the threshold.} Writing $K(A)$ and $R_{\max}(A)$ for the number of radii and the outermost radius below $A_c$, respectively,
\begin{equation}\label{eq:blowup}
K(A)\longrightarrow\infty,\qquad R_{\max}(A)\longrightarrow\infty
\quad\text{as }A\uparrow A_c.
\end{equation}
Also $A_c=\argmax_{A\ge0}\{C(A)-uA\}$, with $C(0)=0$.
\item \emph{Endpoint slopes.} The supremum in~\eqref{eq:kappa} is attained at a finite positive radius. Moreover, $\kappa>u$, $\nu(0+)=\kappa$, and $\nu(\infty)=0$.
\end{enumerate}
\end{theorem}

The representation~\eqref{eq:rings} makes the signaling geometry explicit: the input selects a discrete radius and, at each nonzero radius, a uniform angle. Above and at the threshold, infinitely many radii remain compatible with a finite mean displacement because their probabilities satisfy $\sum_kp_kr_k=A$.

\section{Proof of Theorem~\ref{thm:main}}\label{sec:proof}
We first establish a unique optimizer and a well-defined capacity slope. Analyticity then makes the optimal radii locally finite, while a direct comparison of output and noise densities determines whether those radii are bounded. The endpoint slopes complete the transition argument.

\subsection{The Optimizer and the Capacity Slope}
We establish existence through continuity of the output entropy on the weakly compact feasible set. The mixture representation gives $M_1<\infty$. Differentiating~\eqref{eq:noise} gives $\norm{\nabla\log f}\le L:=u+3/(2\lambda)$. Consequently, $f(y-x)\ge e^{-L\norm x}f(y)$, and Jensen's inequality yields
\begin{equation}\label{eq:density-comparison}
e^{-LA}f(y)\le q_F(y)\le f(0),\qquad \E\norm X\le A.
\end{equation}
The output log-density is also $L$-Lipschitz, with $|\log q_F(y)|\le B_A+L\norm y$ uniformly over feasible inputs. Their output entropies are continuous under weak convergence. Indeed, comparison with the density $w(y)=1/[\pi(1+\norm y)^3]$ gives the uniform tail estimate
\begin{equation}\label{eq:entropy-tail}
\sup_{F:\,\E\norm X\le A}\int_{\norm y>R}|q_F\log q_F|\,dy
=O\!\left(\frac{\log R}{R}\right).
\end{equation}
Together with local dominated convergence, this proves entropy continuity and existence. Moreover, $\phi_N(\omega)=\E e^{-T\norm\omega^2/2}>0$, so convolution by $f$ is injective. Strict entropy concavity therefore gives a unique optimizer, which is rotationally invariant by symmetry.

To study the capacity slope, let
\begin{equation}\label{eq:maxentropy}
H(a)=2\log a+2+\log(\pi/2)
\end{equation}
be the largest entropy at mean radius at most $a$. Independent addition and the output moment bound give
\begin{equation}\label{eq:capacitybounds}
H(A)-h_f\le C(A)\le H(A+M_1)-h_f.
\end{equation}
Thus $C$ is concave and unbounded, hence strictly increasing. Optimizers use the full budget, and strict concavity of mutual information then makes $C$ strictly concave.

For any supergradient $\nu>0$ at budget $A$, variational optimality gives
\begin{equation}\label{eq:kkt}
i_A(x)-\nu\norm x\le c_A:=C(A)-\nu A,
\end{equation}
for every $x\in\R^2$, with equality on $\supp F_A$, where $i_A(x)=\KL(f(\cdot-x)\|q_{F_A})$. The inequality compares the information value of each release location with its cost penalty. Locations in the optimal support attain the common value $c_A$. The log-density bounds justify the variation and give $\norm{\nabla i_A}\le L$. At any nonzero support point $x_0$, equality in~\eqref{eq:kkt} implies
\begin{equation}\label{eq:unique-nu}
\nabla i_A(x_0)=\nu x_0/\norm{x_0}.
\end{equation}
The left side depends only on the unique optimizer, so all supergradients agree. Hence $\nu(A)=C'(A)$ is continuous and strictly decreasing, with $0<\nu(A)\le L$.

\begin{figure*}[!t]
\centering
\includegraphics[width=.72\textwidth]{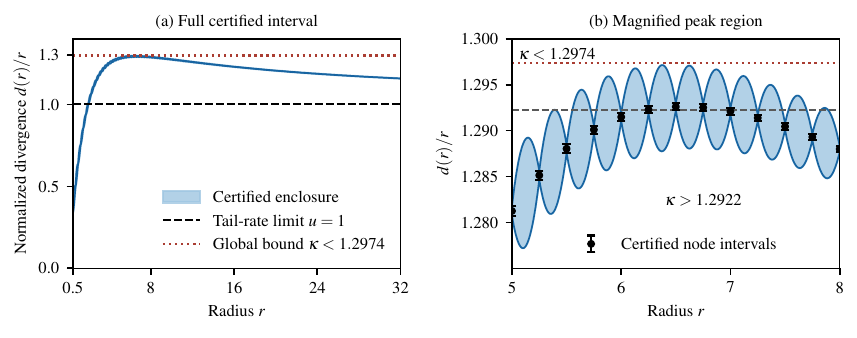}
\caption{Bounds on $d(r)/r$ for $\lambda=u=1$. Panel (a) shows $1/2\le r\le32$, and panel (b) shows the peak region. Shading encloses the curve; scalloped edges reflect interpolation uncertainty. Bars enclose node values. The peak exceeds the tail-rate limit $u=1$; Appendix~\ref{app:numerics} covers remaining radii.}
\label{fig:divergence}
\end{figure*}

\subsection{Local Finiteness of the Optimal Radii}
Following~\cite{tchamkerten2004}, we view the optimal radii as zeros of an analytic Karush--Kuhn--Tucker (KKT) residual. Replacing $n$ in~\eqref{eq:noise} by $y-ze_1$ and taking the principal square root defines a kernel $\widetilde f(y,z)$ holomorphic in $|\Im z|<\lambda$. On every compact subset $K$ of this strip,
$|\widetilde f(y,z)|\le D_K(1+\norm y)e^{-u\norm y}$.
This bound and the linear growth of $|\log q_{F_A}|$ make
\begin{equation}\label{eq:analytic}
\mathcal I_A(z)=-h_f-\int_{\R^2}\widetilde f(y,z)\log q_{F_A}(y)\,dy
\end{equation}
holomorphic, with $\mathcal I_A(r)=i_A(re_1)$ for real $r$.

Rotational symmetry makes $\mathcal I_A$ even, so $\mathcal I_A'(0)=0$. The analytic function $\mathcal G_A(z)=\mathcal I_A(z)-\nu(A)z-c_A$ therefore satisfies $\mathcal G_A'(0)=-\nu(A)\ne0$. Every support radius is a nonnegative zero of $\mathcal G_A$ by~\eqref{eq:kkt}. Since a nonzero analytic function has isolated zeros, these radii are locally finite, including at the origin. Rotational invariance now gives~\eqref{eq:rings}.

\begin{figure}[!t]
\centering
\includegraphics[width=.72\columnwidth]{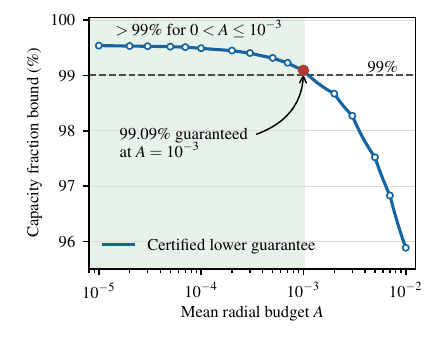}
\caption{Lower bound on the capacity fraction for radius-six on--off signaling, $\lambda=u=1$. Circles mark evaluated budgets. Concavity extends the bound between nodes and the $>99\%$ guarantee to every $0<A\le10^{-3}$.}
\label{fig:fraction}
\end{figure}

\subsection{The Tail Criterion and the Critical Equality}
We now use~\eqref{eq:density-comparison} to determine when the KKT contact set is bounded. For any input of cost at most $A$, write $i_F(x)=\KL(f(\cdot-x)\|q_F)$. Then
\begin{equation}\label{eq:arbitrarytail}
i_F(re_1)\le d(r)+LA.
\end{equation}
If $F$ is supported in a ball of radius $R_0$ centered at the origin, the score bound also gives $q_F\le e^{LR_0}f$, and hence $i_F(re_1)=d(r)+O(1)$.

Meanwhile, the same score bound implies $|d(r)+h_f+\log f(re_1)|\le LM_1$. Thus~\eqref{eq:tailintro} yields
\begin{equation}\label{eq:itail}
d(r)=ur+2\log r+O(1),\qquad r\to\infty.
\end{equation}
If $\nu(A)>u$,~\eqref{eq:arbitrarytail} makes the KKT residual tend to $-\infty$, so its contact radii are bounded and therefore finite. Conversely, bounded optimal support would give
\[
i_A(re_1)-\nu(A)r-c_A=(u-\nu(A))r+2\log r+O(1).
\]
For $\nu(A)\le u$, this diverges to $+\infty$, contradicting~\eqref{eq:kkt}. At the critical slope, the linear terms cancel. The remaining $2\log r$ term grows without bound and eventually violates the KKT inequality for any bounded-support input. This proves~\eqref{eq:criterion}.

\subsection{The Critical Budget and Diverging Radii}
It remains to show that the capacity slope crosses $u$ at a finite budget. The score bound gives $d(r)\le Lr$ and $d(r)\le\chi^2(f(\cdot-re_1)\|f)\le(e^{Lr}-1)^2$, so $d(r)/r\to0$ as $r\downarrow0$. By~\eqref{eq:itail}, this ratio approaches $u$ from above at infinity. Continuity therefore gives a maximum $\kappa>u$ at a finite positive radius.

The capacity-per-unit-cost argument~\cite{verdu1990} identifies $\kappa$ with the initial slope. For every finite-cost input,
\begin{equation}\label{eq:reference}
I(F)=\int d(\norm x)\,dF(x)-\KL(q_F\|f)\le\kappa\E\norm X.
\end{equation}
For fixed $r>0$, the on--off law $F_\epsilon=(1-\epsilon)\delta_0+\epsilon\sigma_r$ has cost $A=\epsilon r$. Its bounded likelihood ratio gives $\KL(q_{F_\epsilon}\|f)=O(\epsilon^2)$, so $I(F_\epsilon)=\epsilon d(r)-O(\epsilon^2)$. Taking $A\downarrow0$ and then the supremum over $r$ yields $\nu(0+)=\kappa$ and $C(0+)=0$. At the other endpoint,~\eqref{eq:capacitybounds} gives $C(A)=O(\log A)$, so concavity implies $\nu(\infty)=0$.

The continuous, strictly decreasing $\nu$ therefore crosses $u$ exactly once, at $A_c\in(0,\infty)$. The support criterion gives the two regimes, and the sign of $C'(A)-u$ identifies $A_c$ as the unique maximizer of $C(A)-uA$.

Finally, weak compactness, entropy continuity, and uniqueness give $F_A\Rightarrow F_{A_c}$ as $A\to A_c$. If the outer radius or ring count stayed bounded along any sequence $A\uparrow A_c$, the limiting radial law would have bounded support or finitely many atoms, respectively. Both contradict its unbounded support at $A_c$. This proves~\eqref{eq:blowup}.\hfill$\square$

\section{Numerical Results}\label{sec:numerics}

To quantify these results, we certify bounds for $\lambda=u=1$, one dimensionless noise shape under $C(A;\lambda,u)=C(A/\lambda;1,\lambda u)$. Scaling lengths by $\lambda$ changes the budget to $A/\lambda$, while $\lambda u$ specifies the remaining noise shape. The numerical example fixes this shape at one. Bounds include quadrature, rounding, and infinite-tail errors.
Appendix~\ref{app:numerics} summarizes the numerical certification procedure.

\subsection{Locating the Support Transition}
We first bound the initial slope and transition budget. Figure~\ref{fig:divergence} encloses $d(r)/r$, whose supremum is $\kappa$. Its peak above $u=1$ illustrates the slope separation that ensures a nonempty finite-ring regime. Over all radii,
\begin{equation}\label{eq:certified}
1.2922<\kappa<1.2974,\qquad 0.065<A_c<2.02.
\end{equation}
Thus the optimizer has finitely many radii for $0<A\le0.065$ and countably infinitely many for $A\ge2.02$; the exact threshold is undetermined. Both bounds on $A_c$ use the achievable rate of radius-four on--off signaling at budget $A=0.2$. The upper bound additionally combines the capacity upper bound with concavity. These bounds can be certified without computing the capacity-achieving input.

\subsection{A Simple Signaling Rule at Small Budgets}
Radius six lies near the peak of the divergence curve in Fig.~\ref{fig:divergence}, suggesting a simple on--off signaling rule. Consider
\begin{equation}\label{eq:radius6family}
F_A^{(6)}=(1-A/6)\delta_0+(A/6)\sigma_6,\qquad 0\le A\le6.
\end{equation}
The transmitter releases at the origin with probability $1-A/6$, or uniformly on the radius-six circle with probability $A/6$, using budget $A$. Thus ``off'' is zero-cost release at the origin; a particle is always released. For this family, $I(F_A^{(6)})/A\to d(6)/6$ as $A\downarrow0$, while $C(A)/A\to\kappa$. The proximity of $d(6)/6$ to $\kappa$ explains the choice of radius six. At $A=10^{-3}$,
\begin{align}\label{eq:trialbounds}
1.2856\times10^{-3}&<I(F_{10^{-3}}^{(6)})<1.2872\times10^{-3},\nonumber\\
I(F_{10^{-3}}^{(6)})&\le C(10^{-3})<1.2974\times10^{-3}.
\end{align}
The capacity fraction exceeds $99.09\%$. Figure~\ref{fig:fraction} extends the calculation to $10^{-5}\le A\le10^{-2}$, guaranteeing over $95.88\%$ at the largest budget. Rate concavity in $A$ and $C(A)\le1.2974A$ give bounds between nodes.

The concavity of $I(F_A^{(6)})$ extends the guarantee to every smaller positive budget. For a concave rate function that vanishes at zero, reducing the budget cannot decrease the rate per unit budget. Since $I(F_0^{(6)})=0$, combining this concavity with the capacity upper bound gives
\begin{equation}\label{eq:uniform99}
\frac{I(F_A^{(6)})}{C(A)}
\ge\frac{I(F_{10^{-3}}^{(6)})}{1.2974\times10^{-3}}>0.99,
\quad 0<A\le10^{-3}.
\end{equation}
The transmitter can therefore achieve over $99\%$ of capacity throughout this range by adjusting only the probability of release on the radius-six circle. The guaranteed range lies entirely below the certified lower bound on $A_c$, placing this near-capacity signaling scheme within the finite-ring regime.

\section{Conclusion}\label{sec:conclusion}
For the FAP channel with fixed isotropic NIG noise and a mean radial displacement constraint, we established a finite-to-infinite ring transition at a unique finite budget. The logarithmic noise-tail correction resolves the critical equality case, showing that optimal support is already unbounded at the threshold. As the budget approaches this threshold from below, both the ring count and the outermost radius diverge, while capacity remains continuously differentiable. Numerical certificates complement this structural characterization by bounding the threshold and guaranteeing near-capacity performance for explicit on--off signaling throughout a small-budget range. Future work will seek tighter threshold bounds, characterize ring-count growth, and construct optimal signaling distributions. Together, our results show how an average displacement budget changes optimal signaling geometry and provide certified simple signaling schemes in the small-budget regime.

\appendices
\section{Numerical Implementation Details}\label{app:numerics}

This appendix describes the certificates for $\kappa$, the achievable
on--off rates, and the threshold $A_c$, all with $\lambda=u=1$.
We use \texttt{python-flint} 0.9.0 (Arb~\cite{johansson2017})
with ball arithmetic and report lower bounds rounded down and upper
bounds rounded up. The common quadrature uses radial midpoints on
$[0,32]$, with exact cell probabilities obtained from the noise-radius
survival function
$S(t)=e^{1-\sqrt{1+t^2}}/\sqrt{1+t^2}$.
The bounds $\norm{\nabla\log f}\le5/2$ and
$\norm{\nabla^2\log f}_{\rm op}\le7/2$ control quadrature error,
while $S(32)$ bounds the omitted noise mass.
Computations of $d(r)$ use 800 radial cells and 256 angular nodes;
trial-input rates use 3200 cells and 1024 nodes, both at 96-bit
precision. Noise moments and entropy are enclosed separately at
128-bit precision using integration with analytic tail bounds.

The certificate for $\kappa$ requires control of $d(r)/r$ over the
entire radius half-line. We enclose $d(r)$ at $r=k/4$,
$k=2,\ldots,128$, and use $|d''|\le7/2$ to bound the values between
grid points. For the remaining radii, $d(r)/r\le7r/4$ when
$r\le1/2$, whereas
\begin{equation}\label{eq:brief-tail}
d(r)\le r+3\log(1+r)-\log(1+r/2)
\end{equation}
controls every $r\ge32$. Together, the grid enclosures and these
analytic bounds cover all $r>0$ and yield the reported bounds on
$\kappa$.

To certify achievable signaling performance, we consider
$F=(1-p)\delta_0+p\sigma_r$ and enclose its mutual information through
$I(F)=p\,d(r)-D(q_F\|f)$, where $q_F=f*F$.
The divergence is enclosed cellwise on the integration region and
with analytic bounds on the infinite tail.
For radius-six signaling, the 16 evaluated budgets span
$10^{-5}$ to $10^{-2}$. These rate enclosures, together with
concavity, give the performance guarantees in Fig.~\ref{fig:fraction}.

Finally, the threshold bounds follow by combining certified rates
with the capacity inequalities. For
$F^{(4)}=(19/20)\delta_0+(1/20)\sigma_4$, whose mean cost is $0.2$,
we obtain $I(F^{(4)})>0.2195$.
Since $A_c$ maximizes $C(A)-A$ and $C(A)\le\kappa A$,
\[
(\kappa-1)A_c
\ge C(A_c)-A_c
\ge C(0.2)-0.2
>0.0195.
\]
Using $\kappa<1.3000$ therefore gives $A_c>0.065$.
For the upper bound, the noise-moment and entropy enclosures give
$M_1<1.1445$ and $h_f>2.7170$.
With $U(A)=H(A+M_1)-h_f$, concavity and the certified rate imply
\begin{equation}\label{eq:acupper}
\nu(2.02)\le\frac{U(2.02)-I(F^{(4)})}{2.02-0.2}
<0.9995<1.
\end{equation}
As $\nu(A_c)=1$ and $\nu$ is strictly decreasing, this yields
$A_c<2.02$, completing the certificate
$0.065<A_c<2.02$.

\clearpage
\section*{Acknowledgment and AI Statement}
The author used ChatGPT (OpenAI; GPT-6 Astra) as an assistive tool for language refinement, manuscript organization, preparation of Fig.~1, and development and routine debugging of selected numerical scripts, including interval-arithmetic routines for divergence bounds and achievable-rate calculations. The author is responsible for all content presented in this paper.

\IEEEtriggeratref{8}

\end{document}